\documentclass[copyright,creativecommons]{eptcs}
\providecommand{\event}{ACL2 Workshop 2026}

\usepackage[T1]{fontenc}
\usepackage{amsmath,amssymb}
\usepackage{graphicx}
\usepackage{listings}
\usepackage{xcolor}

\let\oldtexttt\texttt
\renewcommand{\texttt}[1]{\oldtexttt{\hyphenchar\font=`\-#1}}
\lstdefinelanguage{ACL2}{
  morekeywords={defun,defthm,in-package,include-book,encapsulate,local,
    implies,equal,and,or,not,let,let*,if,cons,car,cdr,declare,ignore,
    rule-classes,hints},
  sensitive=true,
  morecomment=[l]{;},
  morestring=[b]",
}
\newcommand{\repolink}{\url{https://github.com/pcayuela/ACL2-ACmotormodel-check/tree/camera-ready}}

\title{Mechanized Verification of Complex-to-Vector Derivations\\
in a Three-Phase AC Machine Model\thanks{AI disclosure: the ACL2/ACL2(r)
books and substantial parts of the text of this paper were developed with
the assistance of Claude Code, an AI coding agent by Anthropic (see
Section~\ref{sec:tooling} and the Acknowledgments). The author reviewed and
is responsible for every theorem statement, proof script and the text;
correctness of the results rests solely on ACL2's own certification.}}

\author{
Pablo Oscar Cayuela
\institute{Centro Universitario de Desarrollo en Automaci\'on y Rob\'otica\\
Depto.\ Ing.\ Electr\'onica, Universidad Tecnol\'ogica Nacional,
Facultad Regional C\'ordoba, Argentina}
\email{pcayuela@frc.utn.edu.ar}
}

\def\titlerunning{Complex-to-Vector Derivations in a Three-Phase AC Machine Model}
\def\authorrunning{P.\,O.\ Cayuela}

\begin{document}
\maketitle

\begin{abstract}
We use ACL2 and ACL2(r) as an independent proof checker for a chain of
hand-derived algebraic steps in a vectorial reformulation of the
classical complex-domain model of the symmetric three-phase AC machine
(Leonhard, \emph{Control of Electrical Drives}). Complex numbers and
planar vectors are represented as pairs of ACL2 numbers; the few
transcendental facts needed (Euler's formula, angle-difference
identities) are isolated in an \texttt{encapsulate}. We mechanically
prove the complex/dot/cross-product correspondences, the three-phase
collapse lemma, the algebraic core of the space-vector angle, and a
theorem that fixes the sign of the exponent in the torque equation,
confirming an apparent sign error in the originally published
derivation. A more general collapse lemma for an arbitrary root of
$\omega^2+\omega+1=0$ is made unconditional in ACL2(r) by constructing
$e^{j2\pi/3}$ from \texttt{acl2-cosine}/\texttt{acl2-sine}, and the
hypothesis $\mathtt{s3}^2=3$ used throughout is shown to be
satisfiable there. The air-gap integral is not mechanized; we report
how far an attempt got. All books are certified and publicly available.
\end{abstract}

\section{Introduction}

Engineering papers routinely carry out multi-page algebraic
derivations by hand: expanding products, substituting identities,
applying physical constraints, and simplifying. Such derivations are
usually correct, but they are exactly the kind of long, mechanical,
error-prone chain of symbol manipulation that theorem provers were
built to check. This paper is a case study in doing so for a concrete,
non-hardware, non-software artifact: the equations of a three-phase AC
electrical machine.

The source material is \emph{``Modelo vectorial de la m\'{a}quina de
corriente alterna trif\'{a}sica sim\'{e}trica''} (extended
version)~\cite{cayuela2026}, which rewrites the classical
complex-domain model of the symmetric three-phase AC machine due to
Leonhard~\cite{leonhard} in an explicitly vectorial form, exploiting
the standard correspondence between products of complex numbers and
the dot/cross products of the planar vectors they represent
(Needham~\cite{needham}, Ch.~1). Relative to the original
publication, the extended version completes three derivations that
had been stated as direct results without proof: the self/mutual
inductance calculation from the joint magnetic induction, the
collapse of a three-phase trigonometric sum in the definition of the
flux-linkage space vector, and the full derivation of the torque
equation from its original complex form to the final cross-product
expression. This last derivation exposed what appears to be a sign
error in the exponent of the torque equation as previously published:
the corrected derivation yields $e^{+j\varepsilon(t)}$ where the
original text has $e^{-j\varepsilon(t)}$. For readers who want to
check a mechanized result against the full surrounding derivation
rather than the single equation reproduced here, the complete
English-language development --- all 76 equations of the extended
paper and its four figures --- is published as an appendix, with its LaTeX
source, in the paper's GitHub repository~\cite{appendix}. Its equations are
numbered as in this paper and in the books, with a letter for the equations
that the extended version adds (for instance (34a)--(34h)), and its
Section~V lists the equations that each theorem proves.

\paragraph{Relation to earlier publications.} This work was first
published in Spanish at CVM~2026, in two parts: a derivation by hand,
from fundamental concepts, of the vectorial model with its torque sign
correction~\cite{cayuela2026}, and an initial demonstration of that
derivation in ACL2~\cite{cvmia605}. The present paper is the English
account of the mechanization, and goes beyond those papers in three
respects: the analysis of the vacuity of the hypothesis
$\mathtt{s3}^2=3$, with the \texttt{real/rationalp} statements and
their ACL2(r) instances (Section~3.3); the proof that the encapsulated
trigonometric constraints hold for \texttt{acl2-cosine} and
\texttt{acl2-sine}, and the resulting functional instantiation
(Section~3.2); and the verification of the guards of the functions
defined in the books (Section~\ref{sec:availability}).

A sign flip of this kind is a high-consequence claim: it says a
previously published equation is wrong. Before relying on it, we
wanted an independent, mechanical check of every algebraic step in
the derivation chain that produces it --- not just a second human
read-through. ACL2~\cite{acl2} is well suited to this: it is a
first-order, quantifier-free logic with efficient decision procedures
for linear (and, via extensions, some nonlinear) arithmetic, and a
mature proof-development environment for exactly this kind of
``grind through the algebra and tell me if it's actually an identity''
task.

This paper describes the resulting formalization: how complex
numbers/planar vectors were represented, which trigonometric facts had
to be imported as explicit axioms (and why), the six mechanized
results that reconstruct the paper's key derivations, culminating in a
theorem that independently confirms the sign correction, and, as
independent additional material, a strictly more general, ACL2(r)-backed
version of the collapse lemma for an arbitrary primitive cube root of
unity, obtained by mechanically constructing the real
$\omega=e^{j2\pi/3}$ concretely rather than instantiating the three
specific roots the main derivation uses. We are equally interested in stating
clearly what is \emph{not yet} mechanized: Section III.F of the
original paper requires evaluating a definite integral over the
machine's air gap. Plain ACL2 cannot express this at all; ACL2(r)
can, via its Fundamental Theorem of Calculus library, and we identify
the exact antiderivative and library entry point needed. A follow-up
attempt has since mechanized the trigonometric algebra behind that
antiderivative and machine-derived, via an automatic differentiator,
the raw derivative fact for its oscillating term, but stopped short of
completing that mechanization; Section~\ref{sec:not-mechanized}
reports precisely how far it got.

\section{The Vectorial AC Machine Model}

\begin{figure}[!htbp]
\centering
\includegraphics[width=0.8\linewidth]{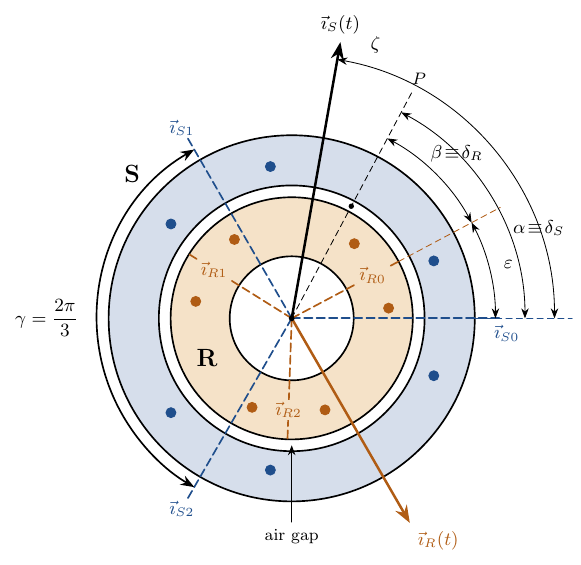}
\caption{Cross-section of the symmetric three-phase machine: stator
(S) and rotor (R) windings $0,1,2$, with axes $\gamma=2\pi/3$ apart (adjacent windings),
separated by the air gap. For a point $P$ of the air gap,
$\alpha\equiv\delta_S$ ($=\delta_0$) and $\beta\equiv\delta_R$
($=\delta_1$) are its angular coordinates measured from the axis of
winding $0$ of the stator and of the rotor, respectively;
$\varepsilon(t)$ is the rotation angle of the rotor, so that
$\alpha=\beta+\varepsilon$. $\zeta$ is the angle of the stator
current space vector $\vec{\imath}_S(t)$. Redrawn after
Leonhard~\cite[Fig.~10.2a]{leonhard}; the assumptions of the model and
the complete derivation are in the companion paper~\cite{cayuela2026},
and this verification is also reported in Spanish
in~\cite{cvmia605}.}
\label{fig:machine}
\end{figure}

Figure~\ref{fig:machine} shows the physical machine the source paper
models: a two-pole, symmetric three-phase AC machine, with stator (S)
and rotor (R) windings spaced $\gamma=2\pi/3$ apart and separated by
an air gap. The generic angle $\delta_k$ measures position around
either winding; $\varepsilon(t)$ is the mechanical rotation angle of
the rotor relative to the stator; $\vec{i}_S(t)$ and $\vec{i}_R(t)$
are the stator/rotor current space vectors this section defines.

The model represents each stator/rotor phase current, magnetomotive
force, flux linkage, and voltage as a two-dimensional vector, using
the identification of $\mathbb{R}^2$ with $\mathbb{C}$: a vector
$(a,b)$ corresponds to the complex number $a+jb$. Two products of
complex numbers recur throughout the derivation:
\begin{align}
AB^{*}+A^{*}B &= 2\,(\vec{A}\cdot\vec{B}) \tag{eq.~6--7}\\
AB^{*}-A^{*}B &= j2\,(\vec{A}\times\vec{B}) \tag{eq.~8--9}
\end{align}
where $A=a+jb$, $B=c+jd$, $A^{*}$ denotes complex conjugation, and
$\cdot,\times$ are the planar dot and cross products. Equation
(9) fixes a convention for the cross product,
$\vec{A}\times\vec{B}:=\mathrm{Im}(AB^{*})=bc-ad$, the
\emph{negative} of the ``physics textbook'' formula $ad-bc$. It follows
Leonhard~\cite{leonhard}, who writes the torque as
$\mathrm{Im}[\,i_S\,(i_R e^{j\varepsilon})^{*}]$ (3rd ed., Eq.~(10.48)).
Needham~\cite[Eq.~(20)]{needham} instead conjugates the first factor,
$\bar a b=\mathbf a\cdot\mathbf b+i(\mathbf a\times\mathbf b)$, so that his
$\mathbf a\times\mathbf b$ is $-\mathrm{Im}(ab^{*})$. The convention is used
consistently throughout, so it is a choice, not an error.

\begin{figure}[!htbp]
\centering
\includegraphics[width=0.8\linewidth]{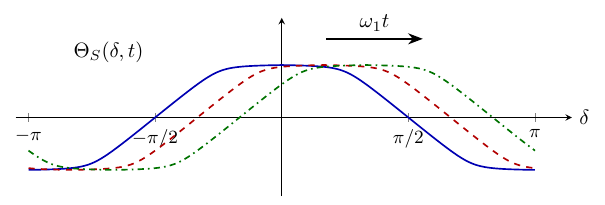}
\caption{Traveling magnetomotive-force wave of the stator,
$\Theta_S(\delta,t)=N\sum_n i_n(t)\,\vartheta(\delta-n\gamma)$, shown
schematically as one waveform shifted in phase by $\omega_1 t=0$
(solid), $\pi/6$ (dashed) and $\pi/3$ (dash-dotted), with the rounded
$\vartheta$ of Fig.~\ref{fig:distfn}. For $\vartheta(\delta)=\cos\delta$
it is exactly $\tfrac32 N I\cos(\omega_1 t-\delta)$. Redrawn after
Leonhard~\cite[Fig.~10.2d, Eq.~(10.2)]{leonhard}; derivation in the
companion paper~\cite{cayuela2026}. Not directly mechanized; shown for
context.}
\label{fig:mmf}
\end{figure}

\begin{figure}[!htbp]
\centering
\includegraphics[width=0.8\linewidth]{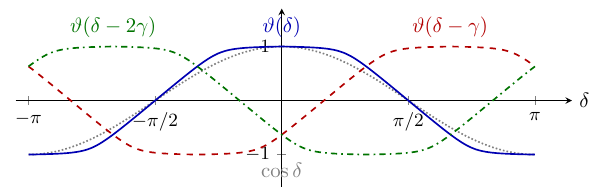}
\caption{Spatial distribution functions $\vartheta(\delta-n\gamma)$ of
the stator windings' magnetomotive force, $\gamma=2\pi/3$ apart.
Leonhard~\cite[Fig.~10.2c]{leonhard} only requires
$-1\le\vartheta\le1$ and sketches a rounded, trapezoid-like shape;
the curves drawn here (a trapezoid with plateau $\pi/2$ and ramps
$\pi/2$, with rounded corners) are a schematic of that sketch. The sinusoidal case
$\vartheta(\delta)=\cos\delta$ (dotted), obtained with reduced winding
pitch and skew, is the one used in the model. See the companion
paper~\cite{cayuela2026}. Not directly mechanized; shown for
context.}
\label{fig:distfn}
\end{figure}

From these two identities the paper builds up, in order: the
space-vector definition of stator/rotor currents and the deduction of
their rotation angle $\zeta_k(t)$ (\S III.C); the magnetomotive force
--- a traveling wave, Fig.~\ref{fig:mmf} --- and magnetic induction of
stator and rotor, built from the per-winding distribution functions
of Fig.~\ref{fig:distfn} (\S III.D--E); the self/mutual inductances
(\S III.F); the flux-linkage space vector and its three-phase
collapse (\S III.H); and finally the torque equation (\S III.K) and
the closed model (\S III.L). Our formalization follows this same
order, mechanizing everything that is pure algebra and explicitly
excluding the one step that is calculus.

\section{Representation Choices}

\subsection{Complex numbers as pairs, not native Lisp complexes}

Common Lisp, and hence ACL2, has a native complex number type, but
ACL2's version of it (\texttt{complex-rationalp}) requires both the
real and imaginary parts to be \emph{rational}. Several quantities in
this formalization are not: $\sqrt{3}/2$ appears in the cube roots of
unity used for the three-phase geometry, and $\cos\theta,\sin\theta$
for a symbolic angle $\theta$ are not representable as rationals at
all. We therefore represent a complex number / planar vector as a
plain \texttt{cons} of two arbitrary ACL2 numbers, and define our own
arithmetic on top of it:

\begin{lstlisting}
(defun cplx (re im) (cons re im))
(defun re   (z) (car z))
(defun imz (z) (cdr z))
(defun cconj  (z)   (cplx (re z) (- (imz z))))
(defun cadd   (z w) (cplx (+ (re z) (re w)) (+ (imz z) (imz w))))
(defun csub   (z w) (cplx (- (re z) (re w)) (- (imz z) (imz w))))
(defun cscale (k z) (cplx (* k (re z)) (* k (imz z))))
(defun cmul   (z w) (cplx (- (* (re z) (re w)) (* (imz z) (imz w)))
                          (+ (* (re z) (imz w)) (* (imz z) (re w)))))
(defun dotp   (z w) (+ (* (re z) (re w)) (* (imz z) (imz w))))
(defun crossp (z w) (- (* (imz z) (re w)) (* (re z) (imz w))))
\end{lstlisting}

With these definitions, equations (6)--(9) are pure polynomial ring
identities in four free real components and are proved without any
trigonometric machinery at all:

\begin{lstlisting}
(defthm eq6-dot-product-real-part
  (equal (re (cadd (cmul z (cconj w)) (cmul (cconj z) w)))
         (* 2 (dotp z w))))

(defthm eq8-9-cross-product-imag-part
  (equal (imz (csub (cmul z (cconj w)) (cmul (cconj z) w)))
         (* 2 (crossp z w))))

(defthm eq9-im-ab-star-is-crossp
  (equal (imz (cmul z (cconj w)))
         (crossp z w)))
\end{lstlisting}

\subsection{Trigonometric identities as explicit axioms}

ACL2, without the ACL2(r) nonstandard-analysis extension, has no
theory of transcendental functions: it cannot derive properties of
sine and cosine from first principles. Equations (10)--(12) of the
paper --- Euler's formula and its relation to the dot product ---
\begin{align}
\cos\delta &= \frac{e^{j\delta}+e^{-j\delta}}{2} \tag{eq.~10}\\
\cos(\delta-\gamma) &= e^{j\delta}\bullet e^{j\gamma} \tag{eq.~12}
\end{align}
(where $\bullet$ is the dot product of Section~2) are genuinely
trigonometric, so we introduce
\texttt{cosine} and \texttt{sine} via \texttt{encapsulate},
constrained to satisfy the standard Pythagorean identity, parity, and
angle-difference formulas:

\begin{lstlisting}
(encapsulate
 (((cosine *) => *) ((sine *) => *))
 (local (defun cosine (x) (declare (ignore x)) 1))
 (local (defun sine   (x) (declare (ignore x)) 0))
 (defthm pythagorean-cos-sin
   (equal (+ (* (cosine x) (cosine x)) (* (sine x) (sine x))) 1))
 (defthm cosine-even      (equal (cosine (- x)) (cosine x)))
 (defthm sine-odd         (equal (sine (- x)) (- (sine x))))
 (defthm cosine-difference
   (equal (cosine (- x y))
          (+ (* (cosine x) (cosine y)) (* (sine x) (sine y)))))
 (defthm sine-difference
   (equal (sine (- x y))
          (- (* (sine x) (cosine y)) (* (cosine x) (sine y)))))
 (defthm acl2-numberp-cosine (acl2-numberp (cosine x)))
 (defthm acl2-numberp-sine   (acl2-numberp (sine x))))
\end{lstlisting}

The witness used to admit this \texttt{encapsulate} is the trivial
constant pair $\cos\equiv 1,\sin\equiv 0$, which happens to satisfy
every listed constraint; this only shows the constraints are
consistent, not that \texttt{cosine}/\texttt{sine} denote the real
trigonometric functions. Every theorem proved afterward should
therefore be read as: \emph{for any pair of functions satisfying these
standard properties of sine and cosine}, the stated identity holds ---
which is exactly what a classical (non-mechanized) proof of the same
fact would also implicitly assume. These assumptions are not
arbitrary: in ACL2(r) all seven constraints of the
\texttt{encapsulate} (the two type facts, the Pythagorean identity,
parity, and the two angle-difference formulas) are theorems, without
hypotheses, about the library's genuinely defined
\texttt{acl2-cosine} and \texttt{acl2-sine}. We prove this in
\texttt{09-\allowbreak nonvacuity-\allowbreak acl2r.lisp}
(\texttt{acl2-trig-pythagorean}, \texttt{-cosine-even},
\texttt{-sine-odd}, \texttt{-cosine-difference},
\texttt{-sine-difference}, and the two type facts), using
\texttt{cosine-of-sums}, \texttt{cos-uminus} and \texttt{sin-uminus}
of \texttt{nonstd/nsa/trig}. We then use ACL2's functional
instantiation to obtain, for the library functions, every theorem of
books 01--05 that mentions the abstract \texttt{cosine}/\texttt{sine}:
Eqs.~(10) and (12), the mutual phase-shift identity, and the torque
theorems (\texttt{eq10-euler-cosine-r}, \texttt{eq12-cosine-difference-is-dotp-r},
\texttt{eq-mutual-phase-shift-r}, \texttt{eq-W-conjugate-r},
\texttt{eq-im-w-is-crossp-r} and \texttt{torque-exponent-sign-is-plus-r},
stated over $e^{j\theta}$ defined from \texttt{acl2-cosine} and
\texttt{acl2-sine}). So the results hold for the real trigonometric
functions, and the \texttt{encapsulate} only lets the plain-ACL2 chain
avoid a dependence on nonstandard analysis. (The mutual phase-shift
identity now assumes \texttt{real/rationalp} components rather than
\texttt{rationalp}, since in ACL2(r) its components are cosines and
sines, which are real but not rational.) With $e^{j\theta}$ defined as
\texttt{(eiz theta)} $=$ \texttt{(cplx (cosine theta) (sine theta))}, both
follow directly, for numeric angles: (10) is stated on real parts,
$\tfrac12\big(\mathrm{Re}\,e^{j\delta}+\mathrm{Re}\,e^{-j\delta}\big)=\cos\delta$
(\texttt{eq10-euler-cosine}), and (12) as
$e^{j\delta}\bullet e^{j\gamma}=\cos(\delta-\gamma)$
(\texttt{eq12-cosine-difference-is-dotp}).

\subsection{$\sqrt{3}$ as a constrained free variable}

The three-phase geometry places coil axes $120^\circ$ apart, so the
cube roots of unity $e^{j0},e^{j2\pi/3},e^{j4\pi/3}$ appear
repeatedly, with real/imaginary parts involving $\sqrt{3}/2$. Since
$\sqrt{3}$ is irrational, it cannot be introduced as an
\texttt{encapsulate} witness, which must be a concrete ACL2 object;
standard ACL2 has no rational number satisfying $x^2=3$. We instead
leave $\sqrt{3}$ as a universally quantified free variable \texttt{s3}
in every affected theorem, with the explicit hypothesis
\texttt{(equal (* s3 s3) 3)}. The three roots are
\begin{lstlisting}
(defun e0 ()   (cplx 1 0))                         ; e^{j0}
(defun e1 (s3) (cplx (- (/ 1 2)) (/ s3 2)))        ; e^{+j2pi/3}
(defun e2 (s3) (cplx (- (/ 1 2)) (- (/ s3 2))))    ; e^{-j2pi/3} = e^{j4pi/3}
\end{lstlisting}

\paragraph{A caveat on vacuity.} This hypothesis is unsatisfiable in
plain ACL2: no ACL2 number has square $3$, so in the plain-ACL2 chain
these theorems are \emph{schematic} and, taken in isolation, vacuously
true. (Nothing in ACL2 can exploit the false hypothesis, so the
intended reading is unaffected, but the theorems alone do not show it
is satisfiable.) Satisfiability does hold in ACL2(r), where
$\mathtt{s3}=\texttt{(acl2-sqrt 3)}$ is a real number with square
$3$. To make this usable, the three theorems that carry the hypothesis
(\texttt{eq-ik-magnitude-squared}, \texttt{eq33-35-three-phase-collapse-lemma}
and \texttt{sign-matters-nonvacuous}) state their numeric hypotheses
with \texttt{real/rationalp}, which is \texttt{rationalp} in plain
ACL2 and \texttt{realp} in ACL2(r), rather than with
\texttt{rationalp}: an earlier version used \texttt{(rationalp s3)},
which excludes $\sqrt3$ even in ACL2(r) because $\sqrt3$ is
irrational. The books are otherwise unchanged and the same scripts
certify under both executables. The ACL2(r) book
\texttt{09-\allowbreak nonvacuity-\allowbreak acl2r.lisp} proves that
\texttt{(acl2-sqrt 3)} is real with square $3$ and instantiates the
three theorems at it, obtaining the same statements \emph{without} any
hypothesis on \texttt{s3} (\texttt{eq33-35-collapse-concrete},
\texttt{eq-ik-magnitude-squared-concrete},
\texttt{sign-matters-concrete}). The results are thus not vacuous in
the setting where $\sqrt3$ exists. We thank the program committee for
pointing this out.

\section{Mechanized Derivations}

\subsection{The $\zeta_k(t)$ space-vector angle (eqs.\ 16--28)}

\begin{figure}[!htbp]
\centering
\includegraphics[width=0.85\linewidth]{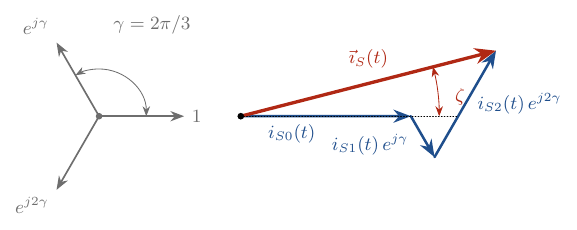}
\caption{Space vector $\vec{\imath}(t)$ as the geometric sum of the
three winding currents $i_{Sn}(t)\,e^{jn\gamma}$, for the instantaneous
balanced values $(i_{S0},i_{S1},i_{S2})=(1.8,-0.5,-1.3)$ ($i_{S0}>0$,
$i_{S1},i_{S2}<0$, as assumed in Leonhard's figure), illustrating the
definitions (16)--(17) below. Redrawn after
Leonhard~\cite[Fig.~10.3a]{leonhard}; derivation in the companion
paper~\cite{cayuela2026}.}
\label{fig:spacevector}
\end{figure}

Given the balanced three-phase currents $i_{k0},i_{k1},i_{k2}$ (with
$i_{k0}+i_{k1}+i_{k2}=0$, eq.~13) and the space-vector definition
(eq.~16, alternative form eq.~17, illustrated in Fig.~\ref{fig:spacevector}),
\begin{align}
\vec{i}_k(t) &= \sum_n i_{kn}(t)\,e^{jn\gamma} \tag{eq.~16}\\
\vec{i}_k(t) &= \sum_n i_{kn}(t)\,e^{jn\gamma} = i_k(t)\,e^{j\zeta_k(t)} \tag{eq.~17}
\end{align}
with $\gamma=2\pi/3$, the paper derives the real and imaginary parts
of $\vec{i}_k(t)$ and, from them, the magnitude and angle
$\zeta_k(t)$. We mechanize the algebraic core --- the real/imaginary
decomposition and the magnitude-squared formula --- deliberately
stopping short of \texttt{atan2} itself, which is transcendental and
multivalued and adds nothing to check beyond the two components
already verified:

\begin{lstlisting}
(defun ik (i0 i1 i2 s3)                       ; eq. 16
  (cadd (cscale i0 (e0))
        (cadd (cscale i1 (e1 s3)) (cscale i2 (e2 s3)))))

(defthm eq16-28-re-ik-balanced
  (implies (equal (+ i0 i1 i2) 0)
           (equal (re (ik i0 i1 i2 s3)) (* 3/2 i0))))

(defthm eq16-28-imz-ik
  (equal (imz (ik i0 i1 i2 s3)) (* (/ s3 2) (- i1 i2))))

(defthm eq-ik-magnitude-squared
  (implies (and (real/rationalp i0) (real/rationalp i1)
                (real/rationalp i2) (real/rationalp s3)
                (equal i0 (- (+ i1 i2)))
                (equal (* s3 s3) 3))
           (equal (+ (* (re (ik i0 i1 i2 s3)) (re (ik i0 i1 i2 s3)))
                     (* (imz (ik i0 i1 i2 s3)) (imz (ik i0 i1 i2 s3))))
                  (* 9/4 (+ (* i0 i0) (* 1/3 (- i1 i2) (- i1 i2))))))
  :hints (("Goal" :nonlinearp t)))
\end{lstlisting}

This is exactly where a sign or factor error would most plausibly
hide (e.g., a $\tfrac{1}{3}$ vs.\ $\tfrac{1}{9}$ slip inside the
square root), so mechanizing it, rather than trusting the by-hand
algebra, was a priority.

\subsection{The three-phase collapse lemma (eqs.\ 33--35)}

This is the most substantial derivation the extended paper adds. The
flux-linkage space vector is originally a sum, over $n=0,1,2$, of
terms each weighted by a trigonometric factor; the claim is that this
sum collapses exactly to the constant vector it is built from, thanks
to the $120^\circ$ symmetry of the three-phase system. Generalized to
an arbitrary planar vector $A$ constant in $n$:
\[
\sum_{n=0}^{2}\tfrac{2}{3}\big(\vec{A}\cdot e^{jn\gamma}\big)\,e^{jn\gamma}=\vec{A}.
\]
We prove this in full generality --- not just for the specific vectors
it is later applied to --- by expanding all three terms with the
concrete roots of unity from Section 3.3 and letting ACL2's arithmetic
(together with $\mathtt{s3}^2=3$) close the resulting polynomial
identity:

\begin{lstlisting}
(defthm eq33-35-three-phase-collapse-lemma
  (implies (and (real/rationalp ra) (real/rationalp ia)
                (real/rationalp s3)
                (equal (* s3 s3) 3))
           (equal (cadd (cscale (* 2/3 (dotp (cplx ra ia) (e0))) (e0))
                  (cadd (cscale (* 2/3 (dotp (cplx ra ia) (e1 s3))) (e1 s3))
                        (cscale (* 2/3 (dotp (cplx ra ia) (e2 s3))) (e2 s3))))
                  (cplx ra ia)))
  :hints (("Goal" :nonlinearp t)))
\end{lstlisting}

Applying this lemma to the flux linkage's \emph{mutual} term (as
opposed to its self term) additionally requires a phase-shift
identity, $\vec{B}\cdot e^{j(n\gamma-\varphi)} = (\vec{B}\,
e^{j\varphi})\cdot e^{jn\gamma}$, used with $\varphi=(-1)^k\varepsilon(t)$.
We prove this too, and note that --- somewhat to our surprise while
mechanizing it --- it does \emph{not} need the Pythagorean identity at
all: both sides reduce, using only the angle-difference formulas, to
the same combination
$\cos(n\gamma)[p\cos\varphi-q\sin\varphi]+\sin(n\gamma)[p\sin\varphi+q\cos\varphi]$,
which ACL2's hint mechanism lets us state precisely via
\texttt{:use} on the two angle-difference lemmas:
\begin{lstlisting}
(defthm eq-mutual-phase-shift
  (implies (and (real/rationalp p) (real/rationalp q)
                (acl2-numberp x) (acl2-numberp phi))
           (equal (dotp (cplx p q) (eiz (- x phi)))
                  (dotp (cmul (cplx p q) (eiz phi)) (eiz x)))))
\end{lstlisting}
Eq.~35 is not itself a separate \texttt{defthm}. The flux-linkage sum
it starts from is, in the appendix~\cite[eq.~(34)]{appendix},
$\vec{\psi}_k(t)=\sum_{n}\tfrac23\big\{L_k\,\vec{i}_k(t)\bullet e^{jn\gamma}+M\,\vec{i}_{k+1}(t)\bullet e^{j(n\gamma-(-1)^k\varepsilon(t))}\big\}\,e^{jn\gamma}$,
with $\varphi=(-1)^k\varepsilon(t)$;
the collapse lemma with $\vec{A}=L_k\vec{i}_k$ reduces the self term,
and the phase shift followed by the collapse lemma with
$\vec{A}=M\vec{i}_{k+1}e^{j\varphi}$ reduces the mutual term, giving the
closed form:
\begin{equation}
\vec{\psi}_k(t) = L_k\,\vec{i}_k(t) + M\,\vec{i}_{k+1}(t)\,e^{j(-1)^k\varepsilon(t)}
\tag{eq.~35}
\end{equation}
which is the flux-linkage space vector our formalization takes as
verified from this point onward.

\subsection{The torque equation sign correction (eqs.\ 40--46)}

This is the highest-stakes claim in the source paper. Starting from
Leonhard's torque equation, eq.~40,
\begin{equation}
T_M(t)=\frac{M}{3\pi}\int_0^{2\pi}
\frac{i_S\,i_R^{*}\,e^{-j\varepsilon(t)}-i_S^{*}\,i_R\,e^{j\varepsilon(t)}}{2j}\,d\beta
\tag{eq.~40}
\end{equation}
and reducing the integral (whose integrand does not depend on
$\beta$) to the intermediate form of eq.~42,
\begin{equation}
T_M(t)=\tfrac{2}{3}\,M\,\mathrm{Im}\big\{\,i_S(t)\,\big[i_R(t)\,e^{j\varepsilon(t)}\big]^{*}\big\}
\tag{eq.~42}
\end{equation}
--- which appear in this form in Leonhard's text (2nd ed., Eq.~(10.36); 3rd ed.,
Eq.~(10.48)), with $i_R e^{+j\varepsilon}$ also drawn in his Fig.~10.6b; we
take them as given and check only what is \emph{derived from} them --- the
paper's chain of reasoning concludes that the torque is
proportional to
$\vec{i}_S(t)\times\big(\vec{i}_R(t)\,e^{+j\varepsilon(t)}\big)$,
eq.~46,
\begin{equation}
\vec{T}_M(t)=\tfrac{2}{3}\,M\Big[\vec{i}_S(t)\times\vec{i}_R(t)\,e^{+j\varepsilon(t)}\Big]
\tag{eq.~46}
\end{equation}
whereas a previously published version of the same equation, shown
here for direct comparison, carries $e^{-j\varepsilon(t)}$ instead:
\begin{equation}
\vec{T}_M(t)\ \text{(original text)}:\quad
\tfrac{2}{3}\,M\Big[\vec{i}_S(t)\times\vec{i}_R(t)\,e^{-j\varepsilon(t)}\Big]
\tag{original}
\end{equation}
We mechanize every step from $W(t):=i_S(t)\,i_R^{*}(t)\,e^{-j\varepsilon(t)}$
(the substitution eq.~42 is stated in terms of) onward:

\begin{lstlisting}
(defun torque-W (i-s i-r eps)
  (cmul i-s (cconj (cmul i-r (eiz eps)))))

(defthm eq-W-conjugate
  (equal (cconj (torque-W i-s i-r eps))
         (cmul (cconj i-s) (cmul i-r (eiz eps)))))

(defthm eq-im-w-is-crossp
  (equal (imz (torque-W i-s i-r eps))
         (crossp i-s (cmul i-r (eiz eps)))))

(defthm torque-exponent-sign-is-plus
  (equal (imz (torque-W i-s i-r eps))
         (crossp i-s (cmul i-r (eiz eps))))
  :hints (("Goal" :use eq-im-w-is-crossp :in-theory nil))
  :rule-classes nil)
\end{lstlisting}

The last theorem restates \texttt{eq-im-w-is-crossp}, from which it is
proved, under a name that records the conclusion; it is not an
independent result. Since \texttt{crossp} is exactly the paper's cross
product (Section~3.1) and \texttt{eiz eps} $=e^{j\varepsilon(t)}$ with a
\emph{positive} exponent, the identity confirms that, starting from $W(t)$
as eq.~42 gives it, the algebra produces the $+\varepsilon(t)$ form of
eq.~46, not the $-\varepsilon(t)$ form previously published. It checks the
step from eq.~42 to eq.~46 only; eq.~42 itself is taken from Leonhard, where it appears in this form. We additionally prove that the correction is not vacuous ---
that swapping the sign genuinely changes the value for concrete
inputs --- to rule out the degenerate possibility that both signs
happen to agree for the relevant class of currents:

\begin{lstlisting}
(defthm sign-matters-nonvacuous
  (implies (and (real/rationalp s3) (equal (* s3 s3) 3))
           (not (equal (crossp (cplx 1 1) (cmul (cplx 1 0) (e1 s3)))
                       (crossp (cplx 1 1) (cmul (cplx 1 0) (e2 s3))))))
  :hints (("Goal" :nonlinearp t)))
\end{lstlisting}
Since $e_1=e^{+j2\pi/3}$ and $e_2=e^{-j2\pi/3}$, this compares the
$+\varepsilon$ and $-\varepsilon$ forms at $\varepsilon=2\pi/3$, with
$\vec{i}_S=1+j$ and $\vec{i}_R=1$.

\subsection{An Independent, More General Collapse Lemma, via ACL2(r)}
\label{sec:generic-omega}

The collapse lemma proved in Section~4.2
(\texttt{eq33-35-three-phase-collapse-lemma}) is, as printed there,
already \emph{unconditional} (modulo the honest $\mathtt{s3}^2=3$
hypothesis of Section~3.3): it instantiates the three concrete roots
$e_0,e_1(\mathtt{s3}),e_2(\mathtt{s3})$ directly and closes the
resulting polynomial identity by nonlinear arithmetic. It is not the
proof described in this subsection, and does not depend on it.

What follows instead is independent, additional material: a strictly
\emph{more general} form of the same lemma, proved for an
\textbf{arbitrary} complex number $\omega$ satisfying only the minimal
polynomial $\omega^2+\omega+1=0$ -- not just the three specific roots
above -- via a cleaner algebraic argument (no zero divisors in the
pair ring, plus the factorization $x^3-1=(x-1)(x^2+x+1)$) rather than
direct coordinate computation. Because plain ACL2 has no rational
complex number satisfying that cubic (its roots are non-real), this
generic lemma, \texttt{TRINARY-COLLAPSE-LEMMA} in
\texttt{06-\allowbreak generic-\allowbreak omega-\allowbreak collapse.lisp}, is necessarily
\emph{conditional} there: ``if $\omega$ satisfies
$\omega^2+\omega+1=0$, then\ldots'' We discharge that condition, and
make the generic lemma unconditional, in a companion ACL2(r) book,
\texttt{06-\allowbreak generic-\allowbreak omega-\allowbreak collapse-\allowbreak acl2r.lisp}, by constructing the
real $\omega=e^{j2\pi/3}$ concretely.

\emph{A note on notation:} that ACL2(r) book is self-contained --- it
does not \texttt{include-book} \texttt{06-\allowbreak generic-\allowbreak omega-\allowbreak collapse.lisp}
itself, since \texttt{nonstd/nsa/trig} can only be certified under the
ACL2(r) executable and, at certify-book time, ACL2 refuses to mix a
book certified under one image with the certification of a book under
the other. Both re-declare the same minimal pair algebra under short
names (\texttt{c+}, \texttt{c*}, \texttt{cplx}, \texttt{im},
\texttt{re}\ldots), so the two are directly comparable, term for term,
side by side.

ACL2(r)~\cite{acl2r} and its \texttt{nonstd/nsa/trig} book, which
defines \texttt{acl2-cosine}/\texttt{acl2-sine} genuinely (via
\texttt{acl2-exp} and nonstandard analysis, not as axioms) and proves
their standard properties as theorems. Rather than deriving
$\cos(2\pi/3)$ from periodicity at $2\pi$ --- which would need
$\texttt{acl2-cosine}(2\pi)=1$, a fact we did not need to locate ---
we obtained it directly from the library's exact values at $\pi/3$
via one application of the angle-addition formula:
\[
\cos\!\left(\tfrac{\pi}{3}+\tfrac{\pi}{3}\right)
= \cos^2\!\tfrac{\pi}{3} - \sin^2\!\tfrac{\pi}{3}
= \left(\tfrac12\right)^2 - \left(\tfrac{\sqrt3}{2}\right)^2 = -\tfrac12,
\]
and similarly $\sin(2\pi/3)=\sqrt3/2$ via the corresponding sine
formula. With $\omega:=(\cos(2\pi/3),\sin(2\pi/3))$ in closed form,
$\omega^2+\omega+1=0$ is a direct algebraic substitution, not an
appeal to $\omega^3=1\wedge\omega\neq1$ and cube-root factoring as we
had originally planned:

\begin{lstlisting}
(defun gamma-val () (+ (* 1/3 (acl2-pi)) (* 1/3 (acl2-pi))))

(defthm cos-gamma-val
  (equal (acl2-cosine (gamma-val)) -1/2)
  :hints (("Goal" :in-theory (enable gamma-val)
           :use ((:instance cosine-of-sums
                             (x (* 1/3 (acl2-pi))) (y (* 1/3 (acl2-pi))))
                 cosine-pi/3 sine-pi/3 sqrt-3-squared-expt))))

(defun omega-real ()
  (cplx (acl2-cosine (gamma-val)) (acl2-sine (gamma-val))))

(defthm omega-real-satisfies-cubic
  (equal (c+ (cplx 1 0) (c+ (omega-real) (c* (omega-real) (omega-real))))
         (cplx 0 0))
  :hints (("Goal" :in-theory (enable c+ c* cplx)
           :use (omega-real-closed-form sqrt-3-squared-expt))))

(defthm trinary-collapse-CONCRETE
  (implies (realpairp A)
           (equal (collapse-sum A (omega-real)) A))
  :hints (("Goal" :use ((:instance trinary-collapse-lemma (omega (omega-real)))
                        omega-real-satisfies-cubic realpairp-omega-real)
                  :in-theory (disable trinary-collapse-lemma))))
\end{lstlisting}

Two mechanical obstacles surfaced here that are worth recording,
since they are easy to lose in a clean write-up but cost real
iteration in the interactive session. First, \texttt{arithmetic-5}
aggressively normalizes \texttt{(* x x)} to \texttt{(expt x 2)}; a
bridging lemma \texttt{(equal (expt x 2) (* x x))} is needed to
connect facts proved in one form to goals stated in the other, and
that bridging lemma must be \emph{disabled} immediately after use, or
it loops against \texttt{arithmetic-5}'s own normalization rule in
the opposite direction. Second, when re-deriving the collapse lemma
generically over an arbitrary \texttt{omega} satisfying the cubic,
ACL2's case-splitting explores a degenerate branch in which
\texttt{omega} is real (its imaginary part is $0$); on that branch
the cubic reduces to $x^2+x+1=0$ for real $x$, which has no real
solution, but ACL2 does not know this unless told. The fix is a
short lemma, $x^2+x+1>0$ for all real $x$ (via $x^2+x+1=(x+\tfrac12)^2+\tfrac34$),
supplied as an explicit \texttt{:use} hint so the branch closes by
contradiction rather than by a failed induction attempt. Both books
--- \texttt{06-\allowbreak generic-\allowbreak omega-\allowbreak collapse.lisp} (the plain-ACL2 conditional
version) and \texttt{06-\allowbreak generic-\allowbreak omega-\allowbreak collapse-\allowbreak acl2r.lisp} (the
ACL2(r) concrete instantiation) --- independently hit this same
degenerate-branch obstacle during development, which is some evidence
that it is a genuine property of the proof search rather than an
artifact of one session's rule ordering; both are now batch-certified
with \texttt{cert.pl} from a clean state (Section~\ref{sec:availability}).

\section{What Was Not Mechanized, and How Far a Second Attempt Got}
\label{sec:not-mechanized}

Section III.F of the source paper computes the self and mutual
inductances of the machine by integrating the magnetic flux density
over the air gap using the ``winding function'' method, which requires
evaluating $\int_0^{2\pi}\cos(\delta-m\gamma)\cos(\delta-n\gamma)\,d\delta$.
Plain ACL2 has no theory of symbolic integration and cannot even state
this goal. ACL2(r) can: its \texttt{nonstd/integrals} book provides a
Fundamental Theorem of Calculus for a constrained pair
\texttt{rcdfn}/\texttt{rcdfn-prime} (a function and its derivative),
\begin{lstlisting}
(defthm ftc-2
  (implies (and (inside-interval-p a (rcdfn-domain))
                (inside-interval-p b (rcdfn-domain)))
           (equal (int-rcdfn-prime a b) (- (rcdfn b) (rcdfn a)))))
\end{lstlisting}
so that mechanizing this integral is a matter of (i) exhibiting the
right antiderivative and (ii) proving, via the derivative rules in
\texttt{nonstd/nsa/derivatives(-composition).lisp}, that it really is
one. We worked out (i) by hand using the product-to-sum identity
already available from Section~3.2: with
$\cos A\cos B=\tfrac12[\cos(A-B)+\cos(A+B)]$, $A=x-m\gamma$,
$B=x-n\gamma$, the antiderivative is
\[
F(x) = \tfrac12\cos[(n-m)\gamma]\,x + \tfrac14\sin[2x-(m+n)\gamma],
\]
and $F(2\pi)-F(0)=\pi\cos[(m-n)\gamma]$ exactly, the sine terms
canceling by $2\pi$-periodicity --- reproducing the identity Section
III.F needs.

\subsection{A follow-up mechanization attempt}
\label{sec:not-mechanized-followup}

A follow-up session, after the rest of this paper was drafted, revisited
step (ii) --- proving $F'=\cos(x-m\gamma)\cos(x-n\gamma)$ in ACL2(r)'s
nonstandard-derivative sense and instantiating \texttt{ftc-2} against
it --- and got further than the ``left as future work'' status above,
though it did not complete it. Two things were established, both
certified from a clean state (\texttt{08-\allowbreak inductance-\allowbreak integral.lisp},
\texttt{ACL2(r)}-only, in the same directory; its winding-spacing
constant is named \texttt{winding-gamma} rather than
\texttt{gamma-val} specifically to avoid clashing with
Section~\ref{sec:generic-omega}'s identically-valued constant when
both books are certified together under \texttt{top-acl2r.lisp}):

First, the product-to-sum identity itself, and its consequence that
the integrand equals the same sum of cosines $F'$ is supposed to
equal, is now a certified theorem rather than a by-hand calculation:
\begin{lstlisting}
(defthm cos-product-to-sum
  (implies (acl2-numberp b)
   (equal (* (acl2-cosine a) (acl2-cosine b))
          (* 1/2 (+ (acl2-cosine (- a b)) (acl2-cosine (+ a b))))))
  :hints (("Goal" :use ((:instance cosine-of-sums (x a) (y b))
                         (:instance cosine-of-sums (x a) (y (- b)))
                         (:instance cos-uminus (x b))
                         (:instance sin-uminus (x b))))))

(defthm inductance-integrand-as-sum
  (implies (acl2-numberp x)
   (equal (inductance-integrand x m n)
          (* 1/2 (+ (acl2-cosine (* (- n m) (winding-gamma)))
                    (acl2-cosine (- (* 2 x) (* (+ m n) (winding-gamma))))))))
  ...)
\end{lstlisting}
Second, the \emph{raw} nonstandard derivative of $F$'s oscillating
term, $\sin(2x-c)$ for a symbolic constant $c$, was obtained
automatically --- not asserted --- from the automatic differentiator
of Reid and Gamboa~\cite{reidgamboa2011} (\texttt{books/nonstd/%
workshops/2011/reid-gamboa-differentiator}), applied directly to
$\sin(2x-c)$'s defining complex-exponential formula:
\begin{lstlisting}
(defderivative sin-2x-minus-c-deriv
  (/ (- (acl2-exp (* #c(0 1) (- (* 2 x) c)))
        (acl2-exp (* #c(0 -1) (- (* 2 x) c))))
     #c(0 2)))
\end{lstlisting}
This macro call alone certifies a theorem stating the nonstandard
differential quotient of that expression is $i$-close to its
derivative, entirely automatically, in the same style as the
\texttt{acl2-sine-derivative} fact used in Section~4.4.

What we did \emph{not} close is connecting that raw exponential-form
derivative back to a statement in terms of \texttt{acl2-sine}/%
\texttt{acl2-cosine} themselves, which is what instantiating
\texttt{ftc-2} against $F$ needs. Our attempts --- chain-rule
composition through \texttt{acl2-sine-derivative}, and direct use of
\texttt{sin-2x-minus-c-deriv} with the definitions of
\texttt{acl2-sine}/\texttt{acl2-cosine} enabled --- ran into rewrite
loops under \texttt{arithmetic-5} and, once those were disabled, into
an explosion of terms from expanding \texttt{(expt (acl2-exp ...) 2)}.
This reflects our proof strategy, not the difficulty of the step: after
acceptance, an AI agent working only from the accepted version of this
paper closed it in ACL2(r) by treating the \texttt{acl2-exp} terms as
opaque variables, proving that
$(\sin(2x-c)-\sin(2y-c))/(x-y)$ is $i$-close to $2\cos(2x-c)$. That
theorem is not part of the books that accompany this paper, and the
integral itself (instantiating \texttt{ftc-2}) remains open. We record
the gap, also in the header of
\texttt{08-\allowbreak inductance-\allowbreak integral.lisp}, rather than
assert the integrated result as a \texttt{defthm} whose name would
suggest it was proved.

\section{Tooling: Interactive Proof Development with an AI Coding Agent}
\label{sec:tooling}

The proof scripts in this paper were developed interactively using
Claude Code, an AI coding agent by Anthropic, driving ACL2 through a
Model Context Protocol (MCP) server exposing session-based
\texttt{admit}/\texttt{prove}/\texttt{certify\_book} tools. In
practice this meant an iterate-and-check loop familiar to any ACL2
user --- state a \texttt{defthm}, let ACL2 reject or accept it, adjust
representation or hints, retry --- except that the mechanical parts of
that loop (proposing a hint after a failed proof attempt, restating a
lemma after a rewrite loop, re-running \texttt{cert.pl} after a
change) were carried out by the agent under the direction of, and with
every resulting theorem statement reviewed by, the human author. This
does not change the epistemic status of the results: ACL2's proof
checker is not more (or less) permissive depending on who or what
proposed a proof script, and every \texttt{defthm} reported in this
paper was independently certified by \texttt{cert.pl} from a clean
session, not merely accepted interactively. We mention the tooling
because we think it is relevant to how this kind of verification
artifact gets produced going forward, not because it changes what was
proved.

The ACL2(r) material of Section~\ref{sec:generic-omega} and the
integral analysis of Section~\ref{sec:not-mechanized} were developed
the same way, against a live ACL2(r) session exposing
\texttt{submit}/\texttt{status}/\texttt{reset} tools over the same MCP
protocol; the degenerate-branch obstacle described in
Section~\ref{sec:generic-omega} was independently rediscovered in both
the plain-ACL2 and ACL2(r) books, which we take as some evidence the
fix is a genuine property of the goal rather than an artifact of one
session's rule ordering. Every book reported in this paper, without
exception, is now batch-certified with \texttt{cert.pl} from a clean
state (Section~\ref{sec:availability}): the plain-ACL2 chain
(\texttt{top.lisp}) and both ACL2(r)-only extensions
(\texttt{top-acl2r.lisp}). One environment-specific note worth
recording: in the environment this repository was developed in, the
shared community-books installation (\texttt{arithmetic-5} and
several foundational \texttt{system} books) was already certified
under the ACL2(r) executable, and \texttt{certify-book} refuses to mix
certificates from the two images. Rather than force a wide
recertification of shared, foundational books under plain ACL2 --
which risks silently breaking unrelated projects in the same
environment that depend on their current ACL2(r) certification -- we
certify \texttt{top.lisp} itself under the ACL2(r) executable too.
This does not change what is proved: none of \texttt{top.lisp}'s own
theorems use any nonstandard-analysis feature, and the same proof
scripts would certify identically under a plain-ACL2 installation
whose shared dependencies were themselves plain-ACL2-certified.

\section{Availability}
\label{sec:availability}

All source files, organized as one ACL2 book per subsection of this
paper, are in the ACL2 community books, in the directory
\texttt{[books]/workshops/2026/cayuela-ac-machine/}, which is listed in
\texttt{[books]/workshops/2026/README}; that is their reference location.
The development version, under the MIT license, is the
\texttt{camera-ready} branch of:
\begin{center}
\repolink{}
\end{center}
All functions defined in the books have verified guards, except those
whose bodies call library functions with unverified guards
(\texttt{acl2-pi}, \texttt{acl2-sine}, \texttt{acl2-cosine}), such as
\texttt{gamma-val}, \texttt{omega-real}, \texttt{eiz-r}
and \texttt{torque-w-r}; each such case is marked in the source.
Three top-level books certify them all, each from a clean state:
\begin{lstlisting}
export ACL2=/path/to/saved_acl2r
cert.pl --acl2 "$ACL2" top        # 00-07, the main chain
cert.pl --acl2 "$ACL2" top-acl2r  # the two ACL2(r)-only extensions
cert.pl --acl2 "$ACL2" top-acl2r-nonvacuity  # 09 (and 00-05)
\end{lstlisting}
\texttt{top.lisp} certifies \texttt{00-\allowbreak complex-\allowbreak vectors.lisp} through
\texttt{07-\allowbreak inductance-\allowbreak note.lisp} (Sections~2--\ref{sec:not-mechanized}
of this paper, including \texttt{06-\allowbreak generic-\allowbreak omega-\allowbreak collapse.lisp}'s
conditional generic lemma); \texttt{top-acl2r.lisp} certifies the two
self-contained ACL2(r)-only books,
\texttt{06-\allowbreak generic-\allowbreak omega-\allowbreak collapse-\allowbreak acl2r.lisp}
(Section~\ref{sec:generic-omega}'s concrete $\omega$) and
\texttt{08-\allowbreak inductance-\allowbreak integral.lisp}
(Section~\ref{sec:not-mechanized-followup}'s inductance-integral
progress); \texttt{top-\allowbreak acl2r-\allowbreak nonvacuity.lisp}
certifies \texttt{09-\allowbreak nonvacuity-\allowbreak acl2r.lisp},
the material of Section~3.3's caveat, which includes books 00--05 and
therefore needs them certified with the ACL2(r) executable. The last
two tops require the ACL2(r) executable and the
\texttt{arithmetic-5}, \texttt{nonstd/nsa}, and
\texttt{nonstd/\allowbreak workshops/\allowbreak 2011/\allowbreak reid-\allowbreak gamboa-\allowbreak differentiator} community
books; see Section~\ref{sec:tooling}'s note on why \texttt{top.lisp}
is certified under ACL2(r) in this environment even though its own
proofs do not need it. The GitHub repository also includes, under
\texttt{docs/}, the LaTeX source and the PDF of the full English-language
derivation referenced in Section~1~\cite{appendix} (all 76 equations and
four figures of the extended source paper, with a table, in its Section~V,
of the equations that each theorem proves), so that
a reader can verify directly which source equation a given
\texttt{defthm} corresponds to without reconstructing the surrounding
derivation by hand. The \texttt{README} of the repository documents the
same honesty boundaries discussed in Sections~4--%
\ref{sec:not-mechanized} of this paper, including the exact wording of
what each theorem does and does not establish.

\section{Related Work}

The use of ACL2 to verify hand-derived mathematics outside its
traditional hardware- and software-verification domains is not new in
spirit --- ACL2 and its predecessor Nqthm have long been used to check
combinatorial and algebraic facts arising from engineering artifacts
--- but engineering electromagnetics specifically is an unusual target
for this style of verification. The representation strategy used in
Sections~3--4 (planar vectors as pairs, with transcendental facts
imported as explicit \texttt{encapsulate} constraints on abstract
\texttt{cosine}/\texttt{sine} functions) is a standard technique for
sidestepping ACL2's lack of native real analysis, and lets the entire
main derivation chain, including the collapse lemma for the concrete
roots the model actually uses, go through in plain ACL2 without
committing to nonstandard analysis at all. Two places where an actual
existence or differentiation claim about the reals \emph{is}
unavoidable arise only in independent, additional material this paper
also reports: Section~\ref{sec:generic-omega} constructs
$\omega=e^{j2\pi/3}$ from \texttt{nonstd/nsa/trig}'s
\texttt{acl2-cosine}/\texttt{acl2-sine} to make the more general,
arbitrary-$\omega$ collapse lemma unconditional, and Section~5
identifies \texttt{nonstd/integrals}' Fundamental
Theorem of Calculus as the entry point for the air-gap integral, with
Section~\ref{sec:not-mechanized-followup} additionally drawing on the
automatic-differentiation workshop contribution of Reid and
Gamboa~\cite{reidgamboa2011} to machine-derive (rather than hand-derive)
one of the two derivative facts \texttt{ftc-2} needs. This combination
--- plain ACL2 for the algebraic bulk, ACL2(r) only where an existence
or differentiation witness is genuinely needed --- seems like a
reasonable default strategy for this style of engineering-mathematics
verification more generally, and we are not aware of prior
electromagnetics case studies that split the work this way.

\section{Conclusion}

We formalized, in ACL2 and ACL2(r), the algebraic core of a vectorial
reformulation of a classical three-phase AC machine model, including
its most substantial added derivation (the three-phase collapse
lemma, established unconditionally in Section~4.2 for the concrete
roots the model uses, and again, independently and more generally,
for an arbitrary primitive cube root of unity via a concretely
constructed $\omega=e^{j2\pi/3}$ in ACL2(r)) and its highest-stakes
claim (a sign correction in the torque equation). Every theorem
reported here has been mechanically verified and is publicly available
for independent replay, with every book -- the plain-ACL2 chain and
both ACL2(r) extensions -- batch-certified by \texttt{cert.pl} from a
clean state. The one derivation step requiring genuine symbolic
calculus --- the air-gap integral of Section~\ref{sec:not-mechanized}
--- was not completed, but a follow-up attempt
(Section~\ref{sec:not-mechanized-followup}) mechanically confirmed the
trigonometric algebra behind its antiderivative and machine-derived
the raw differentiation fact for the antiderivative's oscillating
term, narrowing what remains to a documented, specific proof-engineering
task --- connecting that raw fact to \texttt{acl2-sine}/%
\texttt{acl2-cosine} and instantiating \texttt{ftc-2} --- rather than
an open-ended one. As suggested by a reviewer, we plan to complete the air-gap
integral through the Fundamental Theorem of Calculus
(\texttt{ftc-2}), which would extend the mechanization to the
inductance calculation itself. We hope this case study is useful both as an
independent confirmation of the specific engineering result and as a
template for applying ACL2 and ACL2(r) together to similarly-shaped
derivations in other engineering domains.

\section*{Acknowledgments}

The ACL2 formalization described in this paper was developed
interactively with the assistance of Claude Code and the underlying
Claude models, an AI coding agent and model family by Anthropic, used
as described in Section~\ref{sec:tooling}, including the follow-up
inductance-integral attempt of
Section~\ref{sec:not-mechanized-followup}. Every theorem statement and
proof script was reviewed by the author, and all claims of correctness
rest solely on ACL2's own proof checker, independent of how the proof
scripts were produced. Every book -- the plain-ACL2
chain and both ACL2(r) extensions -- is batch-certified with
\texttt{cert.pl} from a clean state.

\bibliographystyle{eptcs}
\bibliography{refs}
\end{document}